\documentclass[onecolumn,amsmath,amssymb,nofootinbib,floatfix,society=aps,journal=prd,10pt]{revtex4-2}

\usepackage{graphicx}
\usepackage{subfigure}
\usepackage{overpic}
\usepackage{tikz}

\usepackage{bm}
\usepackage{dcolumn}

\usepackage{color}
\usepackage[pagewise]{lineno}

\usepackage{hyperref}

\makeatletter

\newcommand{\Rmnum}[1]{\expandafter\@slowromancap\romannumeral #1@}
\makeatother

\def\be{\begin{equation}}
	\def\ee{\end{equation}}
\def\bea{\begin{eqnarray}}
	\def\eea{\end{eqnarray}}

\begin{document}
\title{ Nonlinear Bottleneck Dynamics in Q-hairy Black Holes }

\author{Yuanyuan Wu$^{1}$, Lang Zhao$^{2}$, Chao Niu$^{1}$ and Cheng-Yong Zhang$^{3}$}
\email[Corresponding author ]{zhangcy@nankai.edu.cn}
\affiliation{
$^{1}$Physics Department, College of Physics and Optoelectronic Engineering,
Jinan University, Guangzhou 510632, China\\
$^{2}$School of Physics and Astronomy,
Beijing Normal University, Beijing 100875, China\\
$^{3}$School of Physics, Nankai University, Tianjin 300071, China
}

\begin{abstract}

The disappearance of equilibrium states at a saddle-node bifurcation can give rise to a prolonged nonlinear relaxation of black holes. We investigate this phenomenon in Einstein–Maxwell theory coupled to a self-interacting charged complex scalar field, which admits black holes with resonant scalar Q-hair. Fully nonlinear numerical evolutions reveal a dynamical bottleneck preceding descalarization, during which a substantial fraction of the scalar-field energy and electric charge remains trapped outside the horizon. Across different scalar-field charge couplings and initial hairy black hole configurations, the bottleneck lifetime exhibits a power-law scaling consistent with \(t_b\propto\epsilon^{-1/4}\). Although the scaling prefactor depends on the initial-data family when criticality is parametrized by the perturbation amplitude, using the mass deviation from the bifurcation point yields an approximately common scaling relation for a fixed scalar-field charge coupling. The evolution of the exterior scalar charge further exhibits approximate data collapse under the temporal and amplitude rescalings motivated by an inertial saddle-node normal form. Our findings suggest that nonlinear bottleneck dynamics is governed primarily by the underlying bifurcation structure rather than the specific mechanism supporting scalar hair, and reveal its role in delaying the redistribution of both energy and electric charge.

\end{abstract}

\maketitle	

\section{INTRODUCTION}\label{S1}
Black hole equilibrium solutions in gravitational theories with additional matter fields can exhibit multiple branches with different stability properties. Such branch structures, including turning points and changes of stability, provide a natural setting for studying nonlinear transitions between distinct black hole configurations \cite{Herdeiro:2015waa,Volkov:1998cc,Herdeiro:2014goa,Herdeiro:2020xmb,Blazquez-Salcedo:2020nhs,BlazquezSalcedo2018}. Although linear perturbation theory and quasinormal-mode analyses characterize the stability and response of individual solutions \cite{LuisBlazquez-Salcedo:2020rqp,Myung:2018jvi,Shafeeque:2024qft,Kokkotas:1999bd,Berti:2009kk,Konoplya:2011qq}, they do not fully describe the nonlinear relaxation that occurs when a system is driven beyond the endpoint of an equilibrium branch. Previous numerical studies have explored several aspects of nonlinear black hole dynamics. These include the dynamical formation and transitions of hairy black holes \cite{Bosch:2019anc,SanchisGual2016PRD,SanchisGual2017}, the nonlinear evolution of unstable charged black holes, including charged superradiant instabilities and black hole bomb processes \cite{Bosch:2016vcp,Zhang:2023qtn,SanchisGual2016PRL,BaakeRinne2016,GuoEtAl2023,GarciaSaenzEtAl2025}, and dynamical scalarization and descalarization in various gravitational theories \cite{Zhang:2021etr,Ye:2026nvr,Liu:2022fxy,Zhang:2021nnn,Zhang:2022cmu,EastRipley2021,JiangEtAl2024,XinShao2024}. However, the extent to which the equilibrium branch structure determines the timescale and dynamical properties of nonlinear relaxation near a bifurcation remains an important open question.

A characteristic dynamical consequence of a saddle-node bifurcation is the emergence of a bottleneck associated with the ghost of the annihilated equilibrium states. Even after the equilibria have disappeared, their remnant structure can continue to influence the system's evolution, causing the dynamical trajectory to spend a prolonged time in a slowly evolving region of phase space before escaping. For generic first-order dissipative saddle-node dynamics, the bottleneck time follows the scaling law \(t_b\propto\epsilon^{-1/2}\), where \(\epsilon\) measures the distance from the critical point \cite{Strogatz2015,Fontich2008,Kuehn_2008}. More generally, the relationship between local bifurcations, slow dynamics, and critical transitions has been extensively discussed within the framework of fast--slow dynamical systems \cite{Kuehn2011}.

However, the static saddle-node bifurcation structure alone does not determine the scaling exponent of the bottleneck time. The exponent depends crucially on the underlying dynamical equations and the relative roles of inertial and dissipative effects. For instance, purely elastic snap-through dynamics have been shown to exhibit a \(t_b\propto\epsilon^{-1/4}\) scaling near the loss of bistability \cite{Gomez_2016}. By contrast, bottlenecking near a saddle-node remnant in a Duffing oscillator has been found to recover the inverse-square-root scaling \cite{Trickey1998}. Related critical transitions have also been investigated in ecological systems \cite{Scheffer2001}. These examples demonstrate that a common static bifurcation structure does not necessarily imply a universal bottleneck-time scaling. Instead, the scaling exponent must be determined through a system-specific analysis of the underlying dynamics.

A recent study of Einstein-Maxwell-scalar (EMS) black holes has revealed a prolonged nonlinear bottleneck near a saddle-node bifurcation, with the bottleneck time following the scaling law \(t_b\propto\epsilon^{-1/4}\) \cite{Zhang:2026erm}. In that model, a systematic asymptotic reduction of the full field equations onto the dominant zero mode yielded an effective inertial saddle-node equation accounting for the observed scaling. This result raises an important question: whether the same bottleneck dynamics and its associated scaling behavior can persist in black hole systems supported by a physically different mechanism of scalar hair.

To address these questions, we investigate the Einstein-Maxwell-Q-hairy (EMQ) black hole model, which provides a physically distinct setting from the EMS system. Unlike the real scalar field nonminimally coupled to the electromagnetic sector in the EMS model, the EMQ system contains a charged complex scalar field with a local \(U(1)\) gauge coupling. Its gauge-covariant derivative is defined as \(D_\mu=\nabla_\mu-iqA_\mu\), and stationary scalar configurations are described by the harmonic ansatz \(\psi(t,r)=\varphi(r)e^{i[\omega t+f(r)]}\). The scalar field is supported by nonlinear Q-ball-type self-interactions and a resonance condition at the black hole horizon. Moreover, the exterior scalar condensate carries a Noether charge, and the total electric charge can be decomposed into contributions associated with the black hole horizon and the exterior scalar field \cite{Herdeiro:2020xmb,Coleman1985Qballs}. During nonlinear evolution, these contributions can be redistributed while the total electric charge remains conserved \cite{Zhang:2023qtn}. The static solution space also differs from that of the EMS model. In particular, the Q-hairy black hole branches do not connect continuously to the bald Reissner--Nordstr\"om (RN) branch, but are separated from it by a finite mass gap \cite{Herdeiro:2020xmb}. This distinction, together with the presence of a charged complex scalar field and its associated nonlinear self-interactions, makes the EMQ model a physically different realization of scalar-haired black holes. It therefore provides a useful setting for examining whether the bottleneck dynamics identified in the EMS model persist when the underlying mechanism supporting scalar hair is changed.

In this work, we investigate the nonlinear evolution of EMQ hairy black holes near a saddle-node bifurcation through fully nonlinear numerical simulations. Our results reveal three progressively deeper aspects of the bottleneck dynamics. First, for different scalar-field charges and initial black hole configurations, independent free-exponent fits using both the perturbation-amplitude deviation $\epsilon_p$ and the mass deviation $\epsilon_M$ yield scaling exponents consistent with $1/4$ within the fitting uncertainties. Second, when the mass deviation $\epsilon_M$ is used to characterize the distance from criticality, the fitted scaling prefactors exhibit approximate clustering among initial configurations with the same scalar-field charge $q$, suggesting that the mass-based parametrization provides a more consistent description of the scaling coefficients. Third, by rescaling the evolution trajectories of the exterior scalar-field charge for a representative initial configuration, we find approximate data collapse within the bottleneck region for both choices of the control parameter. Taken together, these results indicate that the similarity of the bottleneck dynamics extends beyond the scaling exponent to the scaling coefficients and the local evolution trajectories, although the latter two retain certain configuration-dependent features.

This paper is organized as follows. Sec. \ref{S2} introduces the EMQ model, its equations of motion, and the static hairy black hole solutions, followed by an analysis of their saddle-node bifurcation structure. Sec. \ref{S3} investigates the nonlinear evolution of perturbed black holes near the critical point and presents the resulting bottleneck dynamics. Sec. \ref{S4} analyzes the bottleneck-time scaling, examines the dependence of the scaling coefficients on the initial black hole configurations, and investigates the rescaled evolution trajectories. Finally, Sec. \ref{S5} summarizes the main results and discusses their physical implications.
 
 \section{The EMQ Model }\label{S2}
 
The Lagrangian density for the EMQ model is given by (using units where $c=G=1$)
 \begin{equation}\label{eq1}
\mathcal{L} =  R -  F^{\mu\nu}F_{\mu\nu}-D^{\mu}\psi (D_{\mu}\psi)^{*}-V ~,~   V=\mu^{2}\vert\psi\vert^{2}-\lambda\vert\psi\vert^{4}+\nu\vert\psi\vert^{6}
\end{equation}
Here $R$ denotes the Ricci scalar associated with the metric,  $F_{\mu\nu}=\partial_{\mu}A_{\nu}-\partial_{\nu}A_{\mu}$ is the electromagnetic field tensor with $A_\mu$ being the gauge potential, and
$D_{\mu}\psi=\triangledown_{\mu}\psi -iqA_{\mu}\psi $ represents the gauge-covariant derivative, where $q$ denotes the charge of the scalar field and $\psi$ is a complex scalar field \cite{Cheng:2026tzv}. 

The potential $V$
 describes the nonlinear self-interactions of the complex scalar field, where $\mu$ is the scalar mass and $\lambda$ and $\nu$ are positive parameters characterizing the quartic and sextic self-interactions, respectively. Throughout this work, we set $\mu$ = 1, $\lambda$ = 200, and $\nu$ = 10000. Specifically, the negative quartic term provides an attractive self-interaction, while the positive sextic term stabilizes the potential at large field amplitudes. Together, these terms allow localized nonlinear configurations of the Q-ball type. In the probe limit, charged Q-cloud solutions around asymptotically flat, spherically symmetric charged black holes were constructed in Ref. \cite{HongSuzukiYamada:2019Qcloud}. Fully backreacting Q-hairy black-hole solutions, including the backreaction of the scalar field on the metric and gauge field, were subsequently obtained in Ref. \cite{HongSuzukiYamada:2020Qhair}. Such self-interacting potentials are widely used in the construction of Q-balls, boson stars, and hairy black holes \cite{Herdeiro:2020xmb,Coleman1985Qballs,Brihaye:2023hwg,Herdeiro:2014pka,Herdeiro:2017oyt}. Related nonlinear evolution of Q-ball hairy black holes has also been investigated in recent studies \cite{Cheng:2026tzv}.

Starting from the action $S=\intop{d^{4}x\sqrt{-g}\mathcal{L}}$, and applying the principle of least action $\delta S=0$, the equations of motion for the complex scalar field
\begin{equation}
 D_{\mu}D^{\mu}\psi = \frac{\partial V}{\partial \psi^*}=\mu ^{2}\psi-2\lambda\vert \psi \vert ^{2}\psi +3\nu\vert \psi \vert ^{4}\psi ~,
\end{equation}
and the Maxwell equations 
\begin{equation}
\nabla_{\mu}F^{\mu\nu} = \frac{1}{4}iq\left(\psi^{*}D^{\nu}\psi -\psi (D^{\nu}\psi) ^{*}\right)~,
\end{equation}
and the Einstein field equations
\begin{equation}
R_{\mu\nu} - \frac{1}{2}R g_{\mu\nu} =T^{\psi}_{\mu \nu}+2T^A_{\mu \nu}~.
\end{equation}

The corresponding electromagnetic and scalar-field energy–momentum tensors take the forms: 
\begin{equation}
T^{\psi}_{\mu \nu}=\frac{1}{2}\left[D_{\mu}\psi\left(D_{\nu}\psi \right)^{*}+D_{\nu}\psi\left(D_{\mu}\psi \right)^{*}\right]-\frac{1}{2}g_{\mu\nu}\left[D_{\rho}\psi \left(D^{\rho}\psi \right)^{*}+V\left(\vert \psi \vert^2 \right)\right]
\end{equation}
and 
\begin{equation}
T^A_{\mu \nu}=F_{\mu\rho} F_{\nu}^{\ \rho} - \frac{1}{4} g_{\mu\nu} F_{\rho\sigma} F^{\rho\sigma}.
\end{equation}

\subsection{ Equations of Motion }
In order to study the static and dynamical properties of the black holes, we adopt the spherically symmetric Painlevé–Gullstrand (PG) coordinates,
\begin{equation}\label{eq2}
ds^2=-(1-\zeta^2)\alpha^2dt^2+2\zeta\alpha dtdr+dr^2+r^2d\Omega^2,
\end{equation}
Here $\alpha$  and $\zeta$ denote the lapse and shift functions respectively, both of which are dependent on $t, r$, with $\zeta(t, r) = 1$ marking the location of the apparent horizon \cite{Zhang:2023qtn}. 

The gauge field is chosen as $A_\mu dx^\mu=A(t,r)dt$. 
For the purpose of numerically simulating Einstein field equations, scalar field equation and Maxwell  field equations, we introduce three auxiliary variables,
\begin{align}
\Pi &=n^{\mu}D_{\mu}\psi, \label{eq3} \\
\Phi &=\partial_r \psi,
\label{eq4}
\\
E &=\alpha^{-1}\partial_rA.
\label{eq5}
\end{align}
where $n^{\mu}=(\alpha^{-1},-\zeta,0,0)$ is the unit normal vector to the constant‑time slice.

We obtain the following constraint equations: 
\begin{align}
0&=\partial_{r}A-\alpha E ~,\label{eq6}\\
0&=\partial_{r}E+\frac{2E}{r}-\frac{q}{2}Im\left(\Pi\psi^{*}\right)~,\label{eq7} \\
0&=\partial_{r}\alpha+\frac{\alpha r Re(\Pi^{*}\Phi)}{2\zeta}\label{eq8}~,\\
0&=\partial_r \zeta+\frac{\zeta}{2r}- \frac{r(\rho_{\psi}+E^{2})}{2\zeta} - \frac{r Re(\Pi^{*}\Phi)}{2}~.\label{eq9}
\end{align}
and evolution equations
\begin{align}
0&=\partial_{t}E-\frac{1}{2}\alpha q[Im(\Phi \psi^{*})+\zeta Im(\Pi\psi^{*})]~,\label{eq10}\\
0&=\partial_{t}\psi -iqA\psi-\alpha(\Pi+\zeta\Phi)~,\label{eq11}\\
0&=\partial_{t}\Pi-\frac{\partial_{r}(\alpha(\Pi\zeta+\Phi)r^{2})}{r^{2}}-iA\Pi q+\alpha \frac{\partial V}{\partial \psi^{*}}~,\label{eq12}\\
0&=\partial_{t}\zeta-\frac{1}{2}r\alpha\left[(\zeta+\frac{1}{\zeta})Re(\Phi\Pi^{*})+2\rho_{\psi}-V\right].\label{eq13}
\end{align}

Here $\rho_{\psi}=T^{\psi}_{\mu\nu}n^{\mu}n^{\nu}=\frac{1}{2}(\vert\Pi\vert^{2}+\vert \Phi \vert ^{2}+V)$ is the projection of the scalar field stress-energy tensor along $n^{\mu}$.

\subsection{Static solutions}

After obtaining the constraint equations and evolution equations, we further focus on static and spherically symmetric equilibrium configurations of the system. In this case, the metric functions and the electromagnetic potential depend only on the radial coordinate, namely
\begin{equation}
\partial_t \zeta =0,\qquad
\partial_t \alpha =0,\qquad
\partial_t A =0.
\end{equation}

For the complex scalar field, we adopt the harmonic ansatz
\begin{equation}
\psi(t,r)=\phi(r)e^{i(\omega t+f(r))},
\end{equation}
where $\phi(r)$ is a real radial profile function, $\omega$ denotes the scalar-field frequency, and $f(r)$ represents the radial phase function. Although the scalar field itself possesses a harmonic time dependence, the corresponding energy-momentum tensor remains time independent, thereby ensuring that the spacetime configuration is stationary.

For convenience, we introduce a new auxiliary radial function \(B(r)\), defined in terms of the electromagnetic potential \(A(r)\) as
\begin{equation}
A(r)=\frac{\omega+B(r)}{q}.
\end{equation}
The auxiliary electric-field \(E(r)\) is then related to \(B(r)\) by
\begin{equation}
E(r)=\frac{1}{\alpha(r)q}\frac{dB(r)}{dr}.
\end{equation}
The regularity condition at the event horizon requires $\omega=qA(r_h)$, which is equivalent to $B(r_h)=0$.

Substituting the above stationary ansatz into Eqs.~(\ref{eq6})--(\ref{eq9}) and the evolution equations Eqs.~(\ref{eq10})--(\ref{eq13}), the original dynamical partial differential equations reduce to a coupled system of ordinary differential equations with respect to the radial coordinate $r$. Furthermore, since
\begin{equation}
\zeta(r)\sim r^{-1/2}
\qquad (r\rightarrow\infty),
\end{equation}
we introduce a new auxiliary variable
\begin{equation}
s(r)=\sqrt{r}\,\zeta(r),
\end{equation}
in order to extract the known asymptotic behavior and improve the numerical stability of the system.

Finally, we obtain the static field equations,
\begin{align}
0&=s' + \frac{r \left(-r V(\phi^2) + \frac{r^2 B^2 \phi^2}{(-r + s^2)\alpha^2} - 
\frac{2r B'^2}{q^2 \alpha^2} + (-r + s^2)(\phi')^2 \right)}{4 s}~,\\
0&=\alpha'-\frac{r^3 B^2 \phi^2}{2 (r - s^2)^2 \alpha}  - \frac{1}{2} r \alpha (\phi')^2 ~ ,\\
0&= B'' + \left(\frac{2}{r} - \frac{\alpha'}{\alpha}\right)B'-\frac{q^2 r B \phi^2}{2r - 2s^2}~,\\
0&=\frac{1}{r (r - s^2)^2 \alpha^2}
[r^3 B^2 \phi - (r - s^2)\alpha(r(-r+s^2)\alpha'\phi' + \alpha\left(r^2 \phi V'[\phi^2] 
\right.\notag\\
& + (-2r + s^2 + 2r s s')\phi' + 
r(-r+s^2)\phi''))]~.
\end{align}
together with the auxiliary expression
\begin{align}
\rho_\psi&=\frac{1}{2}(V(\phi^2) + \frac{(r + s^2) (\frac{(r^2 B^2 \phi ^2)}{((r - s^2)^2 \alpha ^2)} + \phi'^2)}{r} ~.
\end{align}

To obtain physically acceptable black hole solutions, all fields are required to remain regular at the event horizon and satisfy asymptotic flatness together with finite-energy conditions at spatial infinity. Near the event horizon \(r=r_h\), we perform the Taylor expansions $
X(r)=X_h+X_1(r-r_h)+\mathcal O((r-r_h)^2)$, and $X\in\left\{s,\alpha ,B,\phi \right\}$. Substituting these expansions into the static field equations and requiring all divergent terms to vanish yield the horizon boundary conditions,
\begin{align}
s&=\sqrt{r_{h}}+\frac{1}{4}\, r_h^{\frac{3}{2}}\left(
  \frac{2 B_1^{2}}{q^{2}\,\alpha_h^{2}} + V\bigl(\phi_h^{2}\bigr)
\right)(r-r_h)+\cdots, \\
\alpha&=\alpha_h+\frac{
  2 q^{4} r_h^{3} \alpha_h^{3} \phi_h^{2}
  \bigl(B_1^{2} + \alpha_h^{2}\bigl(V'(\phi_h^{2})\bigr)^{2}\bigr)}{\bigl(2 B_1^{2} r_h^{2} + q^{2} \alpha_h^{2}(-2 + r_h^{2} V(\phi_h^{2}))\bigr)^{2}}(r-r_h)+\cdots, \\
B&=0+B_1(r-r_h)+\cdots, \\
\phi&=\phi_h- 
\frac{
  r_h \phi_h V'(\phi_h^{2}) }{-1 + \frac{B_1^{2} r_h^{2}}{q^{2}\,\alpha_h^{2}} + \frac{1}{2} r_h^{2} V(\phi_h^{2})}(r-r_h)+\cdots.
\end{align}
At spatial infinity, asymptotic flatness and localization of the scalar field require
\begin{equation}
s(r\to\infty)\to \sqrt{2M},\qquad\alpha(r\to\infty)\to1,\qquad
B'(r\to\infty)\to-\frac{qQ}{r^2},\qquad
\phi(r\to\infty)\to0~.
\end{equation}
Therefore, the hairy black hole solutions asymptotically approach the bald RN spacetime in the far-field region.

We solve the static field equations using a Chebyshev pseudospectral collocation method \cite{GrandclementNovak2009}. The semi-infinite radial domain is compactified through the coordinate transformation
\begin{equation}
x=1-\frac{2r_h}{r},\label{eq35}
\end{equation}
which maps $r\in[r_h,\infty)$ onto $x\in[-1,1]$. The field variables $F=\{s,\alpha,B,\phi\}$ are expanded in Chebyshev polynomials at the Chebyshev–Gauss collocation points:
\begin{equation}
x_n=\cos\left(\frac{(2n+1)\pi}{2N}\right),\qquad
F(x)=\sum_{n=0}^{N-1}a_nT_n(x).
\end{equation}
Substituting these expansions into the static field equations and boundary conditions yields a nonlinear algebraic system for the spectral coefficients, which is solved using the Newton–Raphson method.

 We fix the total electric charge $Q$ and scalar-field charge $q$, and apply a continuation procedure by gradually varying the horizon radius $r_h$, thereby tracing the corresponding branches of static solutions in parameter space.
For each converged solution, we extract several physical quantities characterizing the equilibrium configuration, including the total mass $M$, the horizon electric charge $Q_h$, the exterior scalar-field charge $Q_s$, the scalar-field amplitude at the horizon $\phi_h$, the scalar-field frequency $\omega$ and the scalar-field energy $E_\psi$ \cite{Zhang:2023qtn}.

\begin{figure}[htbp]
    \centering
    \begin{tikzpicture}
        \node[anchor=south west] at (0,0) {\includegraphics[height=12cm]{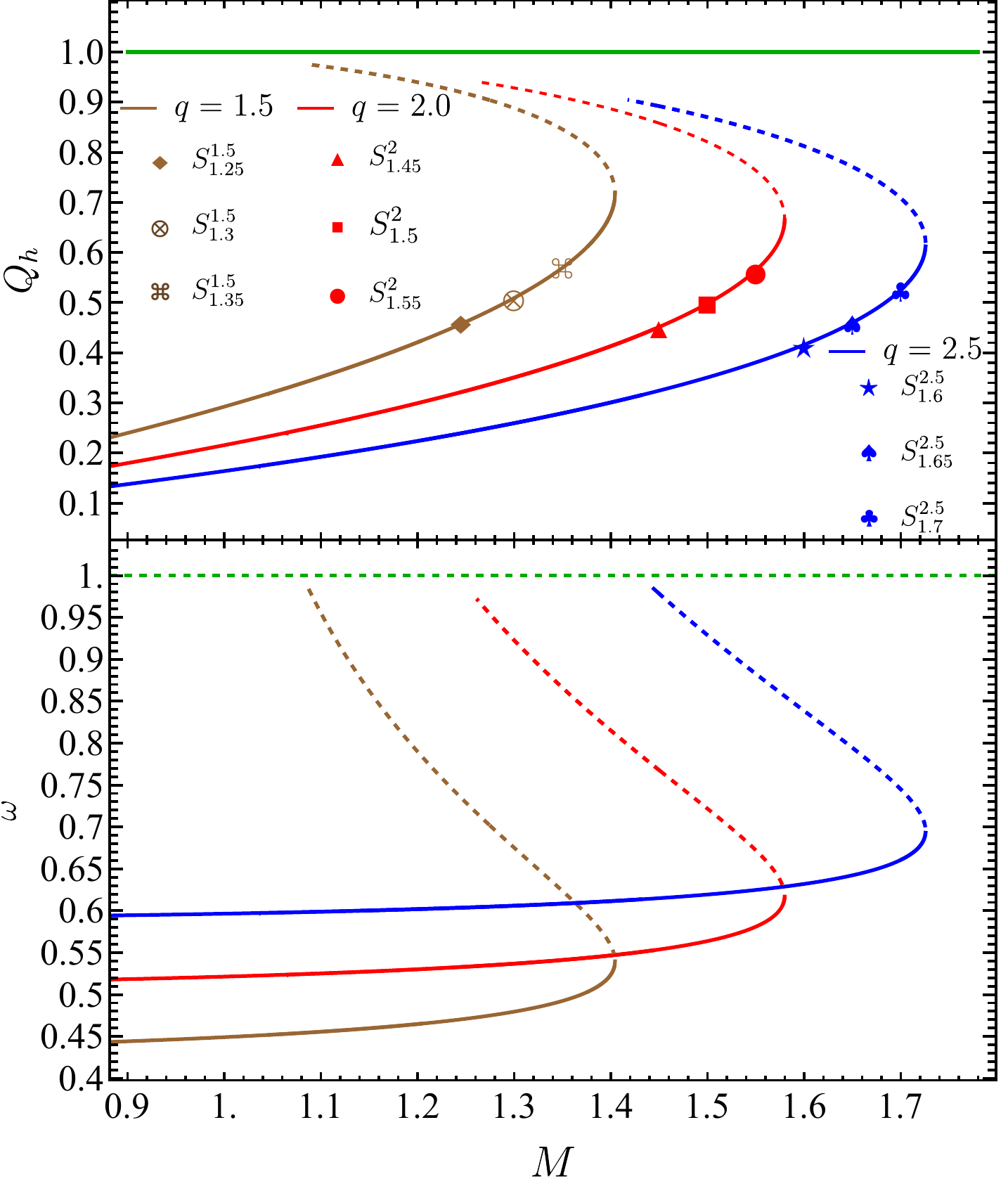}};
    \end{tikzpicture}
    \caption{{Branch structure of static black hole solutions and the corresponding frequency evolution as functions of the total mass $M$ for different scalar-field charge $q$. Top: Horizon electric charge $Q_h$ as a function of the total mass $M$. Bottom: Scalar-field frequency $\omega$ as a function of the total mass $M$. The green solid curve represents the bald Reissner–Nordström (RN) black hole branch. The brown, red, and blue curves correspond to $q$=1.5, $q$=2, and $q$=2.5, respectively. The solid and dashed curves represent the stable and unstable hairy black hole branches, respectively. Different markers indicate selected static configurations on the stable branches.
}
}\label{fig:static solutions}
\end{figure}

By analyzing the behavior of physical quantities along different solution branches, we construct and identify the stable and unstable solutions of the system, and investigate their dependence on the horizon radius and the scalar-field charge $q$ \cite{Zhang:2023qtn}. Since the total electric charge $Q$ remains invariant in our later numerical simulations, we fix $Q$=1 as the unit length scale throughout the analysis. As shown in the upper panel of Fig.~\ref{fig:static solutions}, we present the relation between the horizon electric charge $Q_h$ and the total mass $M$ for $q$=1.5 (brown), $q$=2 (red), and $q$=2.5 (blue). For instance, the red square $S_{1.5}^{2}$ denotes a static black hole configuration with total mass $M$=1.5, chosen from the stable branch for $q$=2.

It is observed that, for each value of $q$, the system admits two hairy black hole branches: a stable branch and an unstable branch. As the mass increases, the two branches approach each other and eventually merge at a turning point, forming a typical saddle-node bifurcation structure \cite{Strogatz2015,Blazquez-Salcedo:2020nhs}. Moreover, increasing the scalar-field charge $q$ shifts the hairy solution branches toward larger values of the mass.

To explain the discontinuity between the unstable hairy branch and the RN bald black hole branch, we further analyze the dependence of the scalar-field frequency $\omega$ on the total mass $M$. As shown in the lower panel of Fig.~\ref{fig:static solutions}, the scalar-field frequency gradually approaches its mass parameter $\mu=1$ when the unstable branch is continued toward the RN branch.
According to the asymptotic behavior of static hairy black hole solutions
$\phi(r)\sim \frac{c_0 e^{-r\sqrt{\mu^{2}-\omega^{2}}}}{r},$
the decay rate of the scalar field is determined by the effective mass
$\mu_{\infty}=\sqrt{\mu^{2}-\omega^{2}}.$
As the frequency approaches $\mu$, the effective mass $\mu_{\infty}$ tends to zero, and the scalar-field profile becomes increasingly extended. For $\omega\geq\mu$, the exponential localization required for a finite-energy bound-state configuration is lost. Consequently, the hairy branch cannot be continuously extended to the bald RN branch through a localized scalar configuration. This behavior is consistent with the finite mass gap observed in the numerical solution space \cite{Herdeiro:2020xmb}.

\section{Dynamical evolution}\label{S3}

To investigate the dynamical evolution of static hairy black holes under perturbations, we fix the total electric charge to \(Q=1\) and select a total of nine representative initial hairy black hole configurations from the stable solution branches shown in Fig.~\ref{fig:static solutions} for \(q=1.5\), \(q=2\), and \(q=2.5\). Perturbations are then imposed on the scalar field of each configuration to examine the nonlinear response of the system and its final dynamical outcome.

To illustrate the numerical evolution scheme and the underlying physical processes in detail, we first focus on the initial black hole configuration \(S^{2}_{1.5}\), which serves as a representative example for examining the nonlinear dynamics. We describe the construction of the perturbation, the numerical evolution method, and the time evolution of the relevant physical quantities. The remaining eight configurations are evolved using the same numerical procedure. Since the computational framework and analysis methodology are essentially identical, their results are presented and discussed collectively in Sec. \ref{S4}.

\begin{figure}[htbp]
    \centering
    \begin{tikzpicture}
        \node[anchor=south west] at (0,0) {\includegraphics[height=8cm]{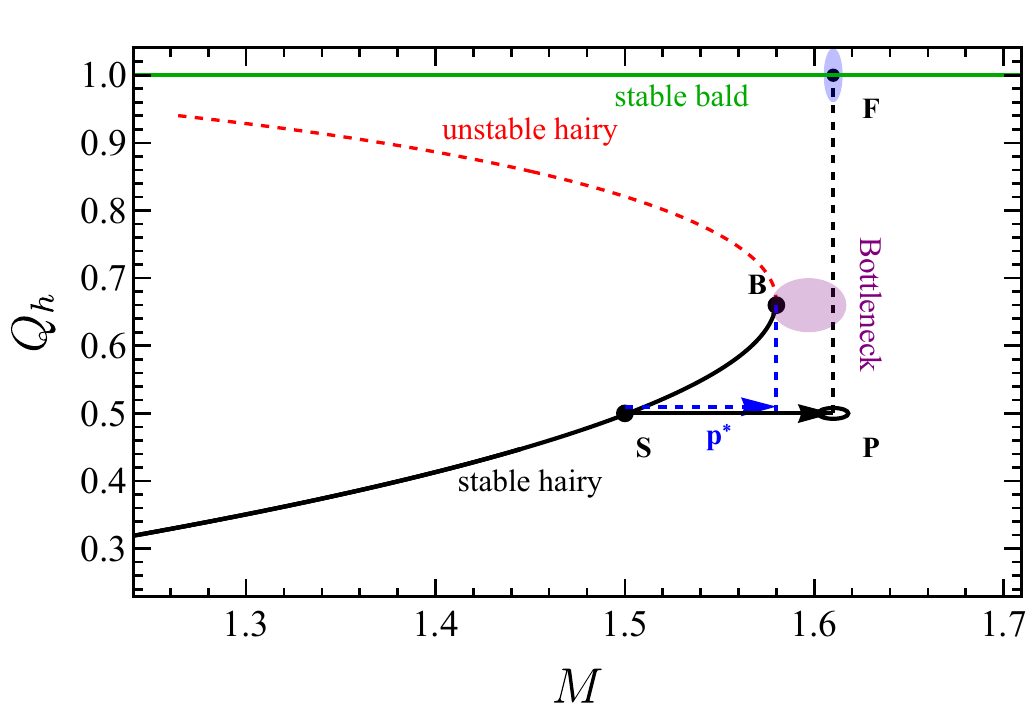}};
    \end{tikzpicture}
    \caption{{Bifurcation structure of the static black hole solution space for $Q=1$ and $q=2$. The static solutions consist of three branches: a stable hairy branch (black solid line), an unstable hairy branch (red dashed line), and a stable bald RN black hole branch (green solid line). The two hairy branches meet and annihilate at point B, forming a classical saddle-node bifurcation. Perturbations are applied to the initial black hole S with total mass $M=1.5$. For small perturbations ($p<p^{*}=0.0258$), the system relaxes to a nearby stable hairy state through standard linear QNM ringing. For stronger perturbations ($p>p^{*}=0.0258$), the system is driven to the nonequilibrium state P, whose total mass exceeds that at the critical point B. Since no hairy solutions exist beyond this point, the system inevitably evolves from P toward the bald RN solution at point F (green solid line).}
} \label{fig:Q1q2}
\end{figure}

As shown in Fig.~\ref{fig:Q1q2}, we impose a localized Gaussian perturbation on the scalar field of the initial stable hairy black hole solution S.
 \begin{equation} \delta\psi=-p \exp\left[-\left(\frac{r-10M}{M}\right)^2\right], 
 \end{equation}
 where $p$ denotes the perturbation amplitude. The perturbed initial scalar field is then given by \begin{equation} \psi(t=0,r)=\psi_s(r)+\delta\psi(r), \end{equation} 
 where $\psi_s(r)$ represents the scalar hair of the static hairy black hole solution.

At the initial time, the matter, gravitational and electromagnetic fields must satisfy the constraint equations. The perturbed complex scalar field $\psi$, together with the auxiliary variables $\Pi$ and $\Phi$ constructed from Eqs.~(\ref{eq3})--(\ref{eq4}), and the metric function $\zeta$ of the static background, are used as inputs to solve the constraint equations Eqs.~(\ref{eq6})--(\ref{eq9}). This procedure reconstructs the metric and electromagnetic variables consistent with the perturbed matter configuration and yields the complete initial data set \begin{equation} \{\alpha_0,\zeta_0,A_0,B_0,\Phi_0,\Pi_0,\psi_0\}. \end{equation} 
The subsequent time evolution is performed using the fourth-order Runge--Kutta (RK4) method. At each RK4 substep, the current field variables are substituted into the evolution equations to evaluate the time derivatives of the dynamical variables $(\zeta,\Pi,\psi)$, from which the corresponding Runge--Kutta coefficients are obtained and intermediate values of $(\zeta,\Pi,\psi)$ are predicted. The constraint equations are then solved again to reconstruct the auxiliary variable $\Phi$ and the metric and electromagnetic functions $(\alpha,A,B)$ corresponding to the updated matter fields. These reconstructed quantities are subsequently substituted back into the evolution equations to compute the next set of Runge--Kutta coefficients. After completing all four RK4 substeps, the field variables at the next time slice are obtained, and the procedure is repeated for subsequent time evolution.

To improve long-term numerical stability, Kreiss--Oliger (KO) dissipation is added at each time step to suppress high-frequency numerical noise. A compactified coordinate transformation Eqs.~(\ref{eq35}) is also employed to include spatial infinity within a finite computational domain, thereby effectively reducing boundary errors and improving computational efficiency. Through this alternating constraint--evolution scheme, the full nonlinear dynamical evolution of the perturbed hairy black hole system can be obtained, allowing us to analyze the decay, growth, and eventual relaxation of scalar-field modes. 

As shown in Fig.~\ref{fig:Q1q2}, for weak perturbations (\(p<p^*=0.0258\)), the system relaxes toward a nearby stable hairy black hole state, consistent with the linear perturbative picture. However, for stronger perturbations (\(p>p^*=0.0258\)), the system is pushed into a nonequilibrium state P whose mass exceeds that of the critical point B. Since hairy solutions no longer exist in this regime, the system inevitably evolves toward the bald RN solution F \cite{Zhang:2021nnn}.

We compare two representative supercritical evolutions, characterized by the perturbation-amplitude deviation  $\epsilon_p=\frac{p-p_*}{p_*}.$
The red dashed curve corresponds to a strong perturbation applied far above the threshold ($\epsilon_p = 1.9380$), while the black solid curve represents a near-critical perturbation ($\epsilon_p = 0.0194$).

\begin{figure}[htbp]
    \centering
    \begin{tikzpicture}
        \node[anchor=south west] at (0,0) {\includegraphics[height=11cm]{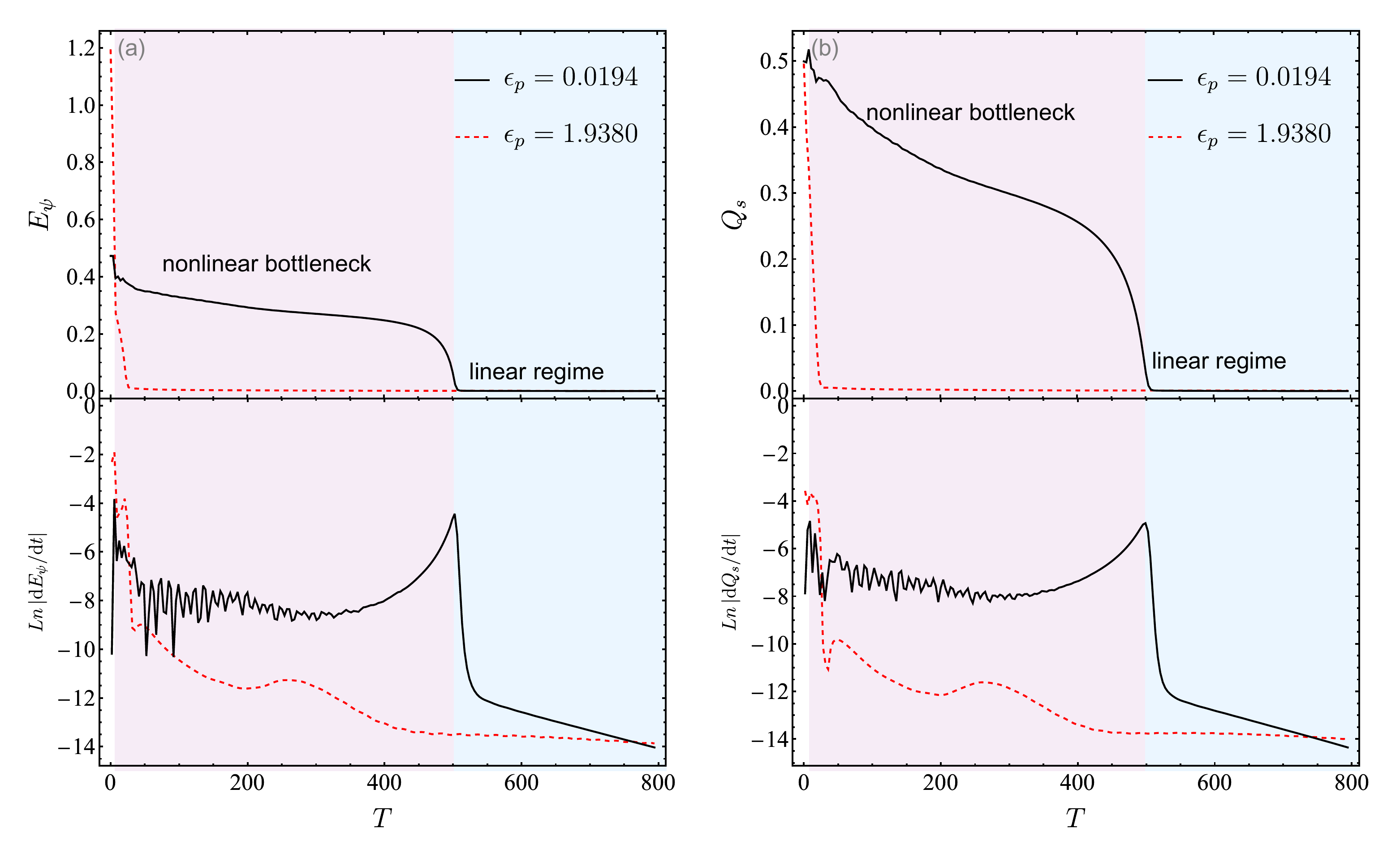}};
    \end{tikzpicture}
    \caption{{Near-critical perturbation-induced bottleneck dynamics, and the evolution of the scalar-field energy dissipation rate and the exterior scalar-field charge dissipation rate. (a) Evolution of the scalar-field energy $E_{\psi}$ (upper panel) and its logarithmic dissipation rate \(\ln|dE_{\psi}/dt|\) (lower panel); (b) Evolution of the exterior scalar-field charge $Q_s$ (upper panel) and its logarithmic dissipation rate \(\ln|dQ_s/dt|\) (lower panel). The black solid curves correspond to the evolution triggered by a near-critical perturbation (\(\epsilon_p = 0.0194\)), while the red dashed curves represent the evolution resulting from a larger perturbation (\(\epsilon_p = 1.9380\)). The purple and blue shaded regions indicate the bottleneck and rapid-dissipation stages, respectively.}
} \label{fig:Bottleneck}
\end{figure}

As shown by the red dashed curves in Fig.~\ref{fig:Bottleneck}(a), when a sufficiently large perturbation is applied, the black hole rapidly absorbs the scalar-field energy $E_{\psi}$ and quickly settles down to a bald state. In contrast, for the near-critical perturbation, the scalar-field energy $E_{\psi}$ outside the black hole (black solid curve) does not decay promptly. Instead, it enters a long-lived bottleneck stage (purple region), during which the scalar-field energy decreases at a slow rate. Subsequently, the energy-loss rate increases abruptly, leading to a rapid depletion of the scalar-field energy (blue region), and the system ultimately evolves into a bald RN black hole.

From Fig.~\ref{fig:Bottleneck}(b), it can be seen that the evolution of the exterior scalar-field charge $Q_s$ exhibits the same qualitative structure as that of the scalar-field energy $E_{\psi}$. Unlike the case with a large perturbation, where the charge is rapidly absorbed by the black hole, the exterior scalar-field charge in the near-critical evolution (black solid curve) changes only slowly over an extended period of time (purple region). The evolution of the exterior scalar-field charge $Q_s$ exhibits a behavior similar to that of the scalar-field energy $E_{\psi}$. For the near-critical perturbation, a substantial fraction of the scalar-field charge remains outside the horizon throughout the bottleneck stage, whereas it is rapidly depleted for the larger perturbation. Together with the behavior of $E_{\psi}$, this prolonged retention of scalar-field energy and charge indicates that the nonlinear relaxation is strongly influenced by the nearby saddle-node bifurcation. The system subsequently escapes from the bottleneck and evolves toward the bald RN state.

\section{BOTTLENECK SCALING AND RESCALED DYNAMICS}\label{S4}

To further investigate this dynamical mechanism, we apply perturbations of different amplitudes to the black hole solution S, thereby systematically varying the perturbation-amplitude deviation
$\epsilon_p$. For each evolution, the duration of the nonlinear plateau is extracted from the evolution of the scalar-field energy $E_{\psi}$, allowing us to study its dependence on the distance from bifurcation.

\begin{figure}[htbp]
    \centering
    \begin{tikzpicture}
        \node[anchor=south west] at (0,0) {\includegraphics[height=12cm]{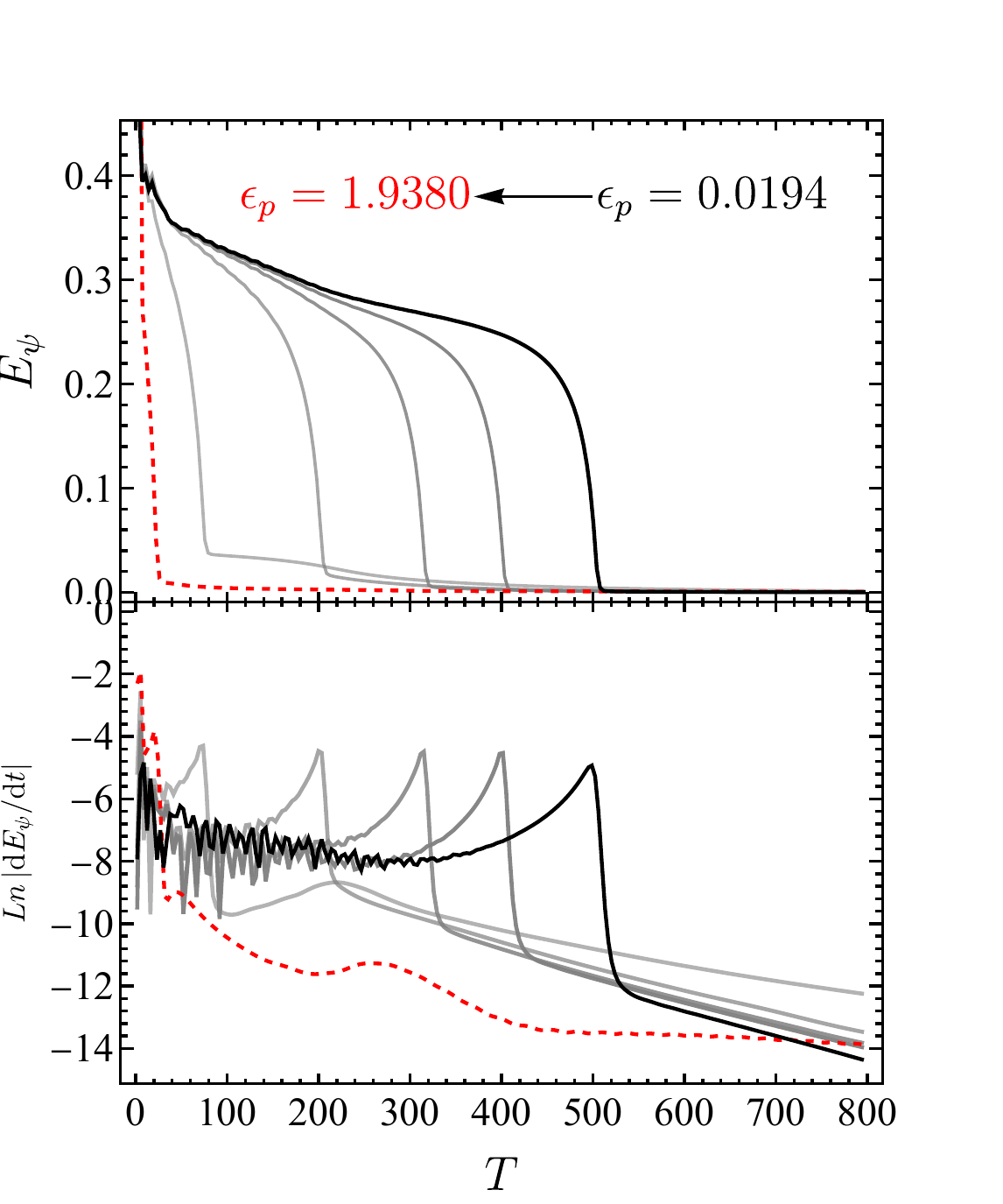}};
    \end{tikzpicture}
    \caption{{Dynamical evolution of the initial black hole S for different perturbation-amplitude deviations \(\epsilon_p\). The upper panel shows the evolution of the scalar-field energy \(E_\psi\) as a function of time \(T\), while the lower panel displays the time evolution of the natural logarithm of the absolute value of its rate of change \(\ln |dE_\psi/dt|\). The black solid curve corresponds to a near-critical perturbation with \(\epsilon_p=0.0194\), whereas the red dashed curve corresponds to a larger deviation \(\epsilon_p=1.9380\). The remaining gray curves represent intermediate values of \(\epsilon_p\). As \(\epsilon_p\) increases, the duration of the nonlinear plateau gradually decreases, and the corresponding bottleneck time becomes shorter.}
} \label{fig:Bottleneckmore}
\end{figure}

As shown in Fig.~\ref{fig:Bottleneckmore}, when the relative deviation increases from $\epsilon_p=0.0194$ (black solid curve) to $\epsilon_p=1.9380$ (red dashed curve), the bottleneck lifetime gradually decreases. This indicates a nontrivial quantitative relationship between the bottleneck duration and the perturbation-amplitude deviation $\epsilon_p$.

To further reveal the quantitative relationship between the bottleneck time and the perturbation-amplitude deviation \(\epsilon_p\), we first introduce a precise definition of the bottleneck time. We define the bottleneck time $t_b$ operationally as the time at which $|dE_{\psi}/dt|$ reaches its maximum following the initial transient. This characteristic time marks the transition from the slowly evolving bottleneck stage to the subsequent rapid dissipation stage, and therefore provides a quantitative measure of the bottleneck duration. Physically, \(t_b\) corresponds to the duration of the nonlinear plateau (the purple shaded region in Fig.~\ref{fig:Bottleneck}).

\begin{figure}[htbp]
    \centering
    \begin{tikzpicture}
        \node[anchor=south west] at (0,0) {\includegraphics[height=8cm]{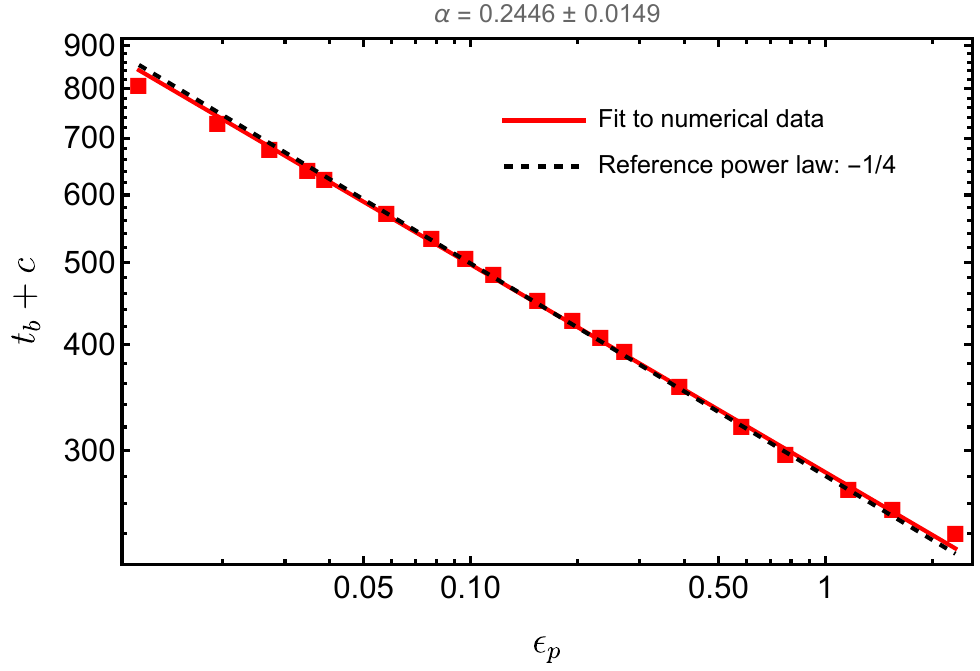}};
    \end{tikzpicture}
    \caption{{ Log-log plot of the shifted bottleneck lifetime $t_b+c$ as a function of the normalized perturbation amplitude $\epsilon_p$ for the initial black hole configuration with $Q$=1, $q$=2, and $M=1.5$. The red squares represent the numerical data, while the red solid line shows the best fit obtained using the unconstrained power-law form $t_b=\gamma \epsilon_p^{-\alpha}-c$, with all three parameters treated as free fitting parameters. The resulting scaling exponent is $\alpha=0.2446\pm0.0149$. The black dashed line represents a reference power law with the fixed exponent -1/4, normalized to intersect the best-fit curve at the geometric center of the plotted interval.}
} \label{fig:LINE}
\end{figure}

To investigate the scaling behavior of the bottleneck lifetime, we first consider a representative initial black hole configuration with \(Q=1\), \(q=2\), and \(M=1.5\). We perform an unconstrained nonlinear fit to the numerical data using the general form
\[
t_b=\gamma \epsilon_p^{-\alpha}-c~,
\]
where $\gamma$, \(\alpha\), and \(c\) are all treated as free fitting parameters. The resulting fit yields
\[
\alpha=0.2446\pm0.0149~,
\]
where the uncertainty denotes the standard error of the fitted exponent. As shown in Fig.~\ref{fig:LINE}, the numerical data are well described by the fitted power law, and the independently determined exponent is consistent with the value \(1/4\) within the fitting uncertainty. For comparison, we also display a reference power law with a fixed exponent of \(-1/4\). The approximate parallelism between the two curves provides further support for the proposed scaling behavior. This result motivates us to examine whether the same scaling exponent persists across different initial black hole configurations.

To test the robustness of this scaling relation, we extend the parameter space by considering three values of the scalar-field charge, $q=1.5$, $2$, and $2.5$. We select nine representative initial black holes from the three static solution branches and extract their corresponding bottleneck times $t_b$. For each initial-data family $i$, we define the
relative deviation of the perturbation amplitude from its critical value as
\begin{equation}
    \epsilon_{p,i} =
    \frac{p-p_{*,i}}{p_{*,i}},
\end{equation}
where $p_{*,i}$ denotes the critical perturbation
amplitude for the $i$-th initial-data family. Similarly, the relative deviation of the total mass from its critical value is defined as
\begin{equation}
    \epsilon_{M,i} =
    \frac{M-M_{*,i}}{M_{*,i}}~,
\end{equation}
where $M_i(p)$ is the total mass of the initial data with perturbation amplitude $p$, and
$M_{*,i}=M_i(p_{*,i})$ is the corresponding critical mass.
Both $\epsilon_{p,i}$ and $\epsilon_{M,i}$ characterize
the distance from criticality, but in terms of different physical quantities.

To examine the dependence of the bottleneck scaling on the choice of the control parameter, we independently fit the bottleneck time using these two parametrizations:
\begin{align}
 t_{b,i}&=\gamma_{p,i}\epsilon_p^{-\alpha_{p,i}}-c_{p,i}~,\\
 t_{b,i}&=\gamma_{M,i}\epsilon_M^{-\alpha_{M,i}}-c_{M,i}~.
 \label{eq:tb-two-param-fits}
\end{align}
Here, $i$ labels the initial black hole configuration. The fitted exponents, together with the corresponding fitting coefficients and the local conversion factor between the two deviation parameters, are summarized in Table.~\ref{tab:free-exponent-coefficients}. For all nine configurations, both $\alpha_{p,i}$ and $\alpha_{M,i}$ are consistent with $1/4$ within their respective fitting uncertainties.

\begin{figure}[htbp]
    \centering
    \begin{tikzpicture}
        \node[anchor=south west] at (0,0) {\includegraphics[height=6cm]{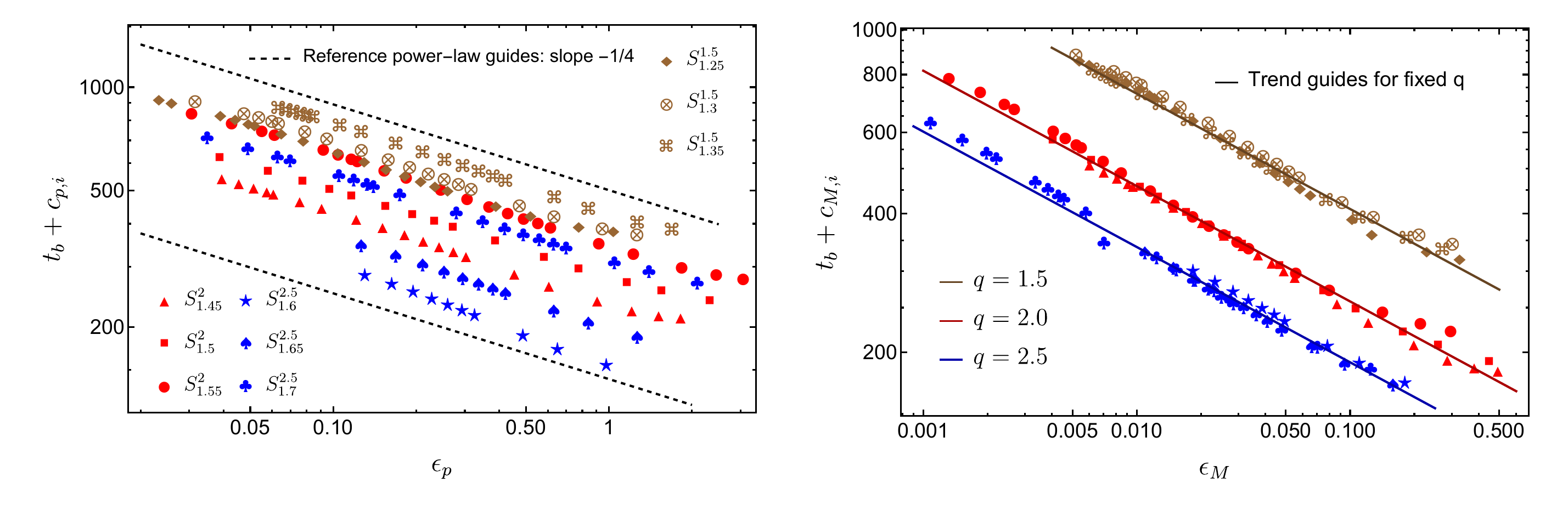}};
    \end{tikzpicture}
    \caption{{Bottleneck scaling behavior for nine initial hairy black hole configurations. The left panel shows the scaling of the shifted bottleneck time $t_b+c_{p,i}$ with the perturbation-amplitude deviation $\epsilon_p$. The black dashed lines indicate reference power-law guides with slope $-1/4$. The right panel shows the scaling of the shifted bottleneck time $t_b+c_{M,i}$ with the mass deviation $\epsilon_M$. The colored solid lines are visual guides illustrating the approximately common slopes of the data for each fixed scalar-field charge $q$; they are not independent quantitative fits. Different colors and symbols distinguish the scalar-field charges and initial black hole masses, respectively. Both panels use the same underlying numerical data points, expressed in terms of two different deviation parameters.
}
} \label{fig:Bottleneckall}
\end{figure}

Fig.~\ref{fig:Bottleneckall} compares the shifted bottleneck time with the two measures of distance from criticality. The left panel shows $t_{b,i}+c_{p,i}$ as a function of $\epsilon_p$, while the right panel shows $t_{b,i}+c_{M,i}$ as a function of $\epsilon_M$. The numerical data exhibit similar power-law trends across the nine configurations. However, the fitted prefactors retain a measurable dependence on the initial-data family. In particular, the data for a fixed scalar-field charge show approximate, rather than exact, collapse when expressed in terms of $\epsilon_M$. These results indicate that the leading scaling exponent is consistent across the nine configurations, whereas the scaling coefficients retain a measurable dependence on the initial-data family and the parametrization of the distance from criticality.

\begin{table}[htbp]
\centering
\caption{Free-exponent fitting parameters and scaling-coefficient comparison for the nine initial black hole configurations. The quantities $\alpha_{p,i}$ and $\alpha_{M,i}$ are obtained from independent fits using $\epsilon_p$ and $\epsilon_M$, respectively. The coefficient predicted from the local parameter conversion is $\gamma_{p,i}C_i^{\alpha_{p,i}}$. The final column gives the symmetric relative discrepancy between this prediction and the independently fitted coefficient $\gamma_{M,i}$. The additive time-offset parameters $c_{p,i}$ and $c_{M,i}$ are independently determined in the two parametrizations. Since the present comparison focuses on the leading scaling coefficients, these offset parameters are not included in Table~I.}
\label{tab:free-exponent-coefficients}

\scriptsize
\setlength{\tabcolsep}{3.5pt}
\renewcommand{\arraystretch}{1.15}

\resizebox{0.95\textwidth}{!}{%
\begin{tabular}{ccccccccc}
\hline
$q$ & $M$ & $\gamma_{p,i}$ & $\alpha_{p,i}$ & $\alpha_{M,i}$ & $C_i$ & $\gamma_{p,i}C_i^{\alpha_{p,i}}$ & $\gamma_{M,i}$ & $\Delta_i$ (\%)\\
\hline
1.5 & 1.25 & 355.830 & $0.255\pm0.027$ & $0.249\pm0.029$ & 0.229 & 244.223 & 244.211 & 0.005\\
1.5 & 1.30 & 421.187 & $0.243\pm0.026$ & $0.255\pm0.025$ & 0.162 & 270.702 & 231.829 & 15.471\\
1.5 & 1.35 & 452.517 & $0.249\pm0.017$ & $0.253\pm0.021$ & 0.096 & 252.266 & 224.847 & 11.494\\
2.0 & 1.45 & 248.222 & $0.249\pm0.017$ & $0.253\pm0.016$ & 0.163 & 157.949 & 140.071 & 11.998\\
2.0 & 1.50 & 283.048 & $0.245\pm0.015$ & $0.249\pm0.009$ & 0.103 & 162.195 & 146.827 & 9.946\\
2.0 & 1.55 & 366.898 & $0.250\pm0.017$ & $0.255\pm0.019$ & 0.042 & 166.539 & 141.894 & 15.981\\
2.5 & 1.60 & 194.201 & $0.256\pm0.037$ & $0.259\pm0.028$ & 0.134 & 116.009 & 103.897 & 11.016\\
2.5 & 1.65 & 224.204 & $0.246\pm0.024$ & $0.243\pm0.017$ & 0.082 & 121.125 & 111.083 & 8.649\\
2.5 & 1.70 & 324.368 & $0.242\pm0.013$ & $0.249\pm0.025$ & 0.031 & 139.447 & 121.800 & 13.510\\
\hline
\end{tabular}%
}
\end{table}

To understand the origin of the observed scaling behavior, we refer to the standard asymptotic analysis of saddle-node bifurcation systems (see Eq.~(3) and the subsequent derivation) \cite{Zhang:2026erm}. Within this theoretical framework, the bottleneck dynamics can be reduced to the evolution of a single slow mode. The dominant degree of freedom can be expressed in terms of the zero-mode amplitude as
\begin{equation}
 \Lambda=\epsilon_M^{1/2}A(T),
\end{equation}
which is expected to be governed, at leading order, by an effective inertial saddle-node equation of the form
\begin{equation}
 \frac{d^2\Lambda}{dT^2}=-\mu\epsilon_M-\beta\Lambda^2,
\end{equation}
where $\mu$ and $\beta$ are determined by the static solution and its zero mode at the bifurcation point. This normal-form equation describes the slow-escape mechanism near the critical point and naturally leads to prolonged residence near $\Lambda\simeq0$, thereby producing the bottleneck behavior. Consequently, the theoretical bottleneck-time exponent $-1/4$ with respect to $\epsilon_M$ is determined by the phase-space structure of the inertial saddle-node dynamics and is independent of the specific values of $\mu$ and $\beta$.

Within this theoretical framework, we now examine the relation between the two measures of deviation from criticality. For a given initial-data family, if the dependence of the total mass $M$ on the perturbation amplitude $p$ is smooth near the critical point, a Taylor expansion around $p=p_*$ gives
\begin{equation}
 M(p)-M_*\simeq\left.\frac{dM}{dp}\right|_{p_*}(p-p_*).
\end{equation}
Consequently, the two relative deviations are related by
\begin{equation}
 \epsilon_M=C_i\epsilon_p+O(\epsilon_p^2),
 \label{eq:epsilon-conversion}
\end{equation}
where
\begin{equation}
 C_i=\frac{p_*}{M_*}\left.\frac{dM}{dp}\right|_{p_*}
 \label{eq:Ci-definition}
\end{equation}
depends on the initial black hole parameters and thus on the initial-data family.

Neglecting the higher-order terms in Eq.~(\ref{eq:epsilon-conversion}), we have $\epsilon_p\simeq\epsilon_M/C_i$. Substituting this relation into the free-exponent fit in terms of $\epsilon_p$ gives
\begin{equation}
 t_{b,i}\simeq\gamma_{p,i}C_i^{\alpha_{p,i}}\epsilon_M^{-\alpha_{p,i}}-c_{p,i}.
\end{equation}
Note that this transformation retains the offset
$c_{p,i}$ from the original parametrization and
does not imply $c_{p,i}=c_{M,i}$, since the two
offsets are independently determined by the
corresponding free-exponent fits. The comparison
below therefore focuses on the leading scaling
coefficients.
Since the independently fitted exponents $\alpha_{p,i}$ and $\alpha_{M,i}$ are consistent within their fitting uncertainties, the corresponding leading coefficients are expected to satisfy the approximate relation
\begin{equation}
 \gamma_{M,i}\simeq\gamma_{p,i}C_i^{\alpha_{p,i}}.
 \label{eq:gamma-conversion}
\end{equation}
The last two coefficient columns in Table~I provide a direct numerical test of this relation.

The symmetric relative discrepancy is defined as
\begin{equation}
 \Delta_i=\frac{2\left|\gamma_{M,i}-\gamma_{p,i}C_i^{\alpha_{p,i}}\right|}
 {\left|\gamma_{M,i}\right|+\left|\gamma_{p,i}C_i^{\alpha_{p,i}}\right|}\times100\%.
\end{equation}
For the nine configurations, the discrepancies range from approximately $0.005\%$ to $15.981\%$, with an average value of about $10.90\%$. Thus, the two parametrizations yield mutually consistent scaling exponents, while their fitted coefficients agree only approximately. Several effects may contribute to the remaining differences. First, $C_i$ characterizes the local linear relation between the two relative deviation parameters near the critical point, whereas higher-order nonlinear corrections to the mass curve may become non-negligible over the finite fitting intervals. Second, in free-exponent fits, correlations among the amplitude, exponent, and time-offset parameters can make the fitted coefficients sensitive to the choice of fitting interval. Third, numerical uncertainties in locating the critical point, evaluating the numerical derivative entering $C_i$, and extracting the bottleneck time may accumulate and further contribute to the observed discrepancies.

At very small deviations, particularly for
$\epsilon_M\lesssim 0.002$, some data points
depart from the power-law trend, possibly due to
uncertainties in determining the critical parameters
and finite numerical resolution. We therefore
restrict the quantitative scaling analysis to the
range where these numerical effects remain under control.

To further examine the dynamical scaling structure of the bottleneck evolution, we focus on a representative initial black hole with $q=2$ and $M=1.5$, and rescale the full time evolution of the exterior scalar-field charge $Q_s$. Motivated by the inertial saddle-node normal form, we introduce the rescaled variables
\begin{equation}
T=\epsilon^{1/4}(t-b),\qquad
X=\frac{Q_s-Q_s^*}{\epsilon^{1/2}},
\end{equation}
where $Q_s^*$ is the exterior scalar-field charge of the bifurcation solution, $\epsilon$ denotes the distance from criticality, and $b$ is a time-shift parameter used to align the escape stage of different evolution curves. In practice, $b$ plays the same role as the time-offset parameter appearing in the bottleneck-time fit, differing only by notation and sign convention.

\begin{figure}[htbp]
    \centering
    \begin{tikzpicture}
        \node[anchor=south west] at (0,0) {\includegraphics[height=5.7cm]{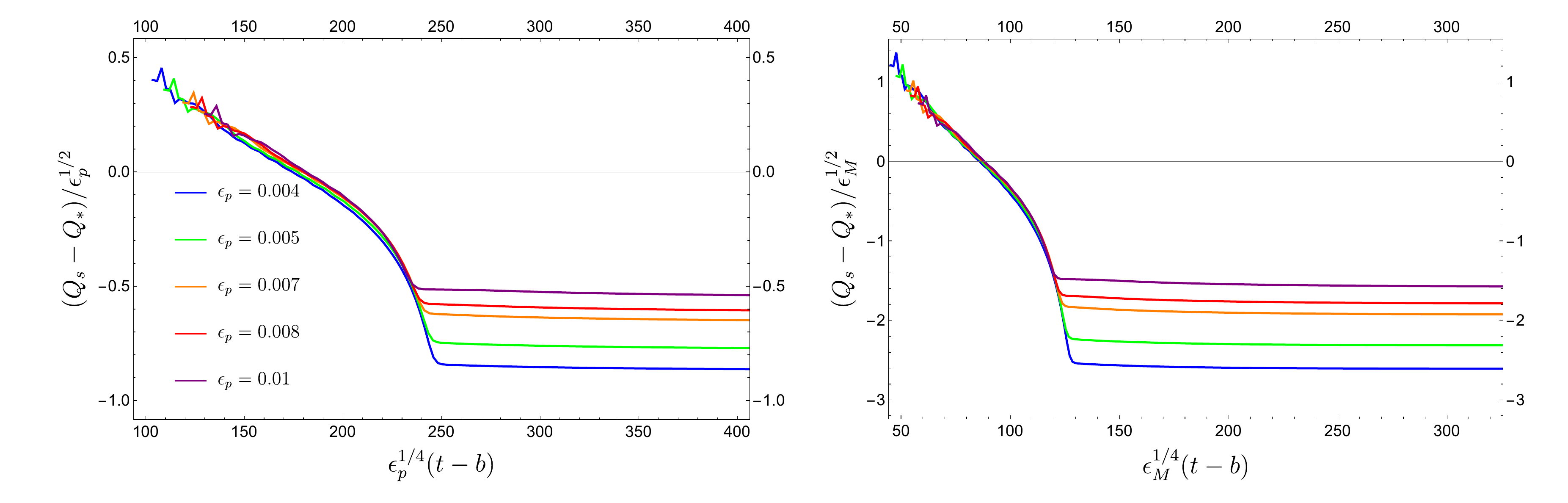}};
    \end{tikzpicture}
    \caption{{Rescaled evolution of the exterior scalar-field charge $Q_s$ for the representative initial black hole with $q=2$ and $M=1.5$. The vertical axis is the rescaled charge deviation, and the horizontal axis is the rescaled time. Here $Q_s^*$ denotes the exterior scalar-field charge of the bifurcation solution, and $b$ is a time-shift parameter introduced to align the escape stage of different evolution curves. The left panel uses $\epsilon_p$ as the control parameter, with $T_p=\epsilon_p^{1/4}(t-b), X_p=\frac{Q_s-Q_s^*}{\epsilon_p^{1/2}}$. The right panel uses $\epsilon_M$ as the control parameter, with $T_M=\epsilon_M^{1/4}(t-b), X_M=\frac{Q_s-Q_s^*}{\epsilon_M^{1/2}}$. In both panels, the curves show the clearest collapse in the bottleneck region near the slow-evolution stage, while the late-time separation is expected because the system eventually relaxes toward a bald Reissner--Nordstr\"om black hole with $Q_s\to 0$.}
} \label{fig:A-X}
\end{figure}

We consider two alternative choices of the control parameter, namely $\epsilon_p$ and $\epsilon_M$, and the corresponding rescaled evolutions are shown in Fig.~\ref{fig:A-X}. The left panel uses $\epsilon_p$, while the right panel uses $\epsilon_M$. In both cases, the rescaled curves exhibit a clear tendency to cluster together in the bottleneck region, especially near the slow-evolution stage around $X\approx 0$. This behavior supports the interpretation that the bottleneck dynamics is governed by a common slow mode associated with the saddle-node bifurcation.

It is important to emphasize, however, that the rescaled variable $X=(Q_s-Q_s^*)/\epsilon^{1/2}$ is expected to provide the most meaningful collapse only in the near-bifurcation regime. Once the system leaves the bottleneck region and evolves toward the final bald Reissner--Nordstr\"om black hole, the exterior scalar-field charge approaches zero, $Q_s\to 0$, so that
\begin{equation}
X\to -\frac{Q_s^*}{\epsilon^{1/2}}.
\end{equation}
Therefore, the separation of the late-time plateaus for different $\epsilon$ is not a breakdown of the scaling law, but rather an inevitable consequence of evolving away from the local bottleneck neighborhood. In this sense, the scaling collapse is physically meaningful primarily in the vicinity of the bottleneck transition, whereas the late-time divergence reflects the global relaxation toward the hairless final state.

Together with the bottleneck-time scaling relation established above, these rescaled evolution curves provide further evidence that the bottleneck effect is controlled by the local phase-space structure of an inertial saddle-node bifurcation, rather than by fine-tuning of individual initial perturbations.

\section{Discussion}\label{S5}

The nonlinear evolution of the EMQ black holes is closely connected to the structure of their equilibrium solution space. The stable and unstable Q-hairy branches meet at a turning point and disappear through a saddle-node bifurcation, whereas the bald Reissner--Nordstr\"om (RN) branch remains separated from the hairy branches by a finite mass gap. This structure determines the possible outcomes of perturbations near the critical point. Subcritical perturbations lead to relaxation toward a nearby stable hairy configuration, while supercritical perturbations drive the system beyond the endpoint of the hairy branch. Since no corresponding hairy equilibrium exists beyond this point, the system undergoes a prolonged bottleneck before eventually approaching the bald RN state. The results therefore demonstrate how the global structure of equilibrium branches can influence the nonlinear relaxation of black holes.

A central finding of this work is that the independently fitted bottleneck-time exponents are consistent with $1/4$ across all nine initial configurations. This behavior is particularly interesting because the EMQ model supports scalar hair through a charged complex scalar field with Q-ball-type self-interactions, rather than the nonminimal scalar coupling considered in the EMS model. The persistence of a similar scaling exponent in these two physically distinct systems suggests that the leading bottleneck-time scaling may be insensitive to the specific mechanism responsible for supporting scalar hair. 

In contrast to the scaling exponent, the leading scaling prefactors retain a noticeable dependence on the initial-data family. As discussed in Sec.~\ref{S4}, the local conversion between the perturbation-amplitude deviation and the mass deviation provides an approximate relation between the corresponding fitted coefficients. The comparison in Table.~\ref{tab:free-exponent-coefficients} shows that this conversion reproduces the mass-based coefficients with reasonable accuracy, although non-negligible discrepancies remain. Moreover, the mass-based coefficients exhibit approximate clustering among configurations with the same scalar-field charge parameter $q$. These observations suggest that using the mass deviation provides a more consistent characterization of the leading scaling coefficients within a fixed $q$ family. Nevertheless, the prefactors are not strictly universal and continue to retain information about the initial black hole configuration and the choice of control parameter.

The similarity in bottleneck lifetimes is also reflected in the rescaled evolution of the exterior scalar-field charge. For the representative initial configuration with $q=2$ and $M=1.5$, the rescaled trajectories exhibit approximate collapse within the bottleneck region for both choices of the control parameter. This indicates that the observed similarity is not restricted to the bottleneck duration but also extends to the local evolution of the exterior scalar condensate. However, this collapse is limited to the near-bifurcation regime. Once the system leaves the bottleneck and approaches the bald RN state, the exterior scalar-field charge tends to zero, $Q_s\rightarrow 0$, and the rescaled trajectories separate. Thus, the observed similarity should be interpreted as a local property of the bottleneck dynamics rather than a universal description of the entire nonlinear relaxation process.

A possible interpretation of the observed scaling is provided by the inertial saddle-node normal form discussed in Sec.~\ref{S4}. The consistency between the numerical exponents and its predicted scaling suggests that a dominant slow mode may govern the EMQ dynamics near the critical point. Nevertheless, the corresponding effective equation has not yet been derived directly from the full EMQ field equations. In particular, how the gauge coupling, scalar self-interactions, and redistribution of electric charge between the horizon and the exterior scalar field contribute to the effective slow dynamics remains to be clarified. A systematic reduction of the EMQ equations near the bifurcation point is therefore an important direction for future work. Such a derivation would establish whether the common bottleneck-time exponent observed in the EMS and EMQ models originates from the same underlying inertial mechanism.

\section{Acknowledgments}

This work is supported by the National Natural Science Foundation of China (NSFC) under Grants No. 12375048.

\bibliographystyle{modified-apsrev4-2}  
\bibliography{refs}

\end{document}